\documentclass{aa}  
\usepackage{graphicx}
\usepackage{xcolor}
\usepackage{mathrsfs}
\usepackage{txfonts}

\usepackage{chemformula}
\newcommand{\pyratbay}{\textsc{Pyrat Bay}}
\newcommand{\chemcat}{\textsc{chemcat}}
\newcommand{\thirteen}{\ch{^{13}CO}}
\newcommand{\twelve}{\ch{^{12}CO}}
\newcommand{\deltathirteen}{$\delta$\ch{^{13}CO}}

\definecolor{colblue}{rgb}{0.012, 0.262, 0.875}
\definecolor{colred}{rgb}{1.0, 0.194, 0.139}
\definecolor{colgreen}{rgb}{0.108, 0.618, 0.118}
\newcommand\gravity[1]{\textcolor{colgreen}{#1}}
\newcommand\sinfoni[1]{\textcolor{colred}{#1}}
\newcommand\joint[1]{\multicolumn{2}{c}{\textcolor{colblue}{#1}}}

\usepackage{pdflscape}
\usepackage[flushleft]{threeparttable}

\newcommand{\blfootnote}[1]{%
  \begingroup
  \renewcommand\thefootnote{}\footnote{#1}%
  \addtocounter{footnote}{-1}%
  \endgroup
}
\begin{document} 

\def\percc{\rm cm^{-3}}
\def\kms{\rm km\,s^{-1}}
\def\persqcm{\rm cm^{-2}}
\def\micron{\mu{\rm m}}
\def\htwo{\rm H_2}
\def\diaz{\rm N_2H^+}
\def\ddiaz{\rm N_2D^+}
\def\htwodplus{\rm H_2D^+}
\def\dtwohplus{\rm D_2H^+}

   \title{Sub-Solar $^{12}$CO/$^{13}$CO ratio detected in the atmosphere of YSES~1~b with GRAVITY at VLTI}

\author{S. Spezzano\inst{1} \and P. E. Cubillos\inst{2,3} \and P. Caselli\inst{1} \and L. Carone\inst{2} \and J. Kammerer\inst{4} \and Ch. Helling\inst{2} \and G. Bourdarot\inst{1} \and H.A. Bunn\inst{1} \and F. Eisenhauer\inst{1} \and K. Kravchenko\inst{1}  \and S. Lacour\inst{5} \and O. Sipil\"a\inst{1} \and P. Woitke\inst{2} }

\institute{Max-Planck-Institut f\"ur Extraterrestrische Physik, Giessenbachstrasse 1, 85748 Garching, Germany \and 
Space Research Institute, Austrian Academy of Sciences,
Schmiedlstrasse 6, A-8042, Graz, Austria \and
INAF -- Osservatorio Astrofisico di Torino, Via Osservatorio 20, 10025
Pino Torinese, Italy INAF, Torino Observatory \and European Southern Observatory, Karl-Schwarzschild-Str. 2, 85748 Garching, Germany \and Laboratoire d’Instrumentation et de Recherche en Astrophysique, Observatoire de Paris, PSL University, CNRS, Sorbonne Universit\'e, Universit\'e Paris Cit\'e, 5 place Jules Janssen, 92195 Meudon, France
}

\abstract 
{Chemistry has the potential to unravel the diversity of exoplanets by linking their observed compositions to the physical and chemical conditions under which they formed and evolved within protoplanetary disks. Recent detections of rare isotopologs in exoplanetary atmospheres offer a new diagnostic that has long been used to study the physical and chemical evolution of star-forming regions.}
{We aim to measure the $^{12}$CO/$^{13}$CO ratio in the atmosphere of the young giant planet YSES~1~b, that orbits around a young, Solar analogue. }
{We used the GRAVITY instrument with the four 8.2 m telescopes of the Very Large Telescope Interferometer to observe the
K-band spectrum of YSES~1~b with high resolution ($R = 4000$). We characterized the atmosphere of YSES~1~b using the {\pyratbay} retrieval framework, which employs Bayesian nested sampling to constrain atmospheric properties from the observed spectrum.}
{We detect $^{13}$CO in the atmosphere of YSES~1~b and retrieved a sub-Solar $^{12}$CO/$^{13}$CO ratio of 39$^{+7}_{-6}$, consistent with previous measurements with SINFONI at similar spectral resolution, but not consistent with results based on CRIRES+ observations at higher spectral resolution ($R = 100\,000$).}
{The atmospheric C/O and $^{12}\mathrm{C}/^{13}\mathrm{C}$ ratios are complementary tracers of giant planet formation, providing insights into the relative contributions of gas and solids, the chemical composition of the natal protoplanetary disk, and the planet's formation and migration history. While these observables are influenced by multiple processes, including cloud formation, isotope fractionation, and atmospheric evolution, their full diagnostic potential can be unlocked by combining atmospheric observations with state-of-the-art chemical models that follow isotopic and molecular evolution from star-forming regions to exoplanetary atmospheres. The sub-Solar $^{12}\mathrm{C}/^{13}\mathrm{C}$ ratio measured for YSES~1~b with SINFONI and GRAVITY points to a carbon isotopic composition that highlights the need to consider the chemical environment and formation history of planets forming at large orbital separations.}

\keywords{ planets and satellites: atmospheres – planets and satellites: composition – planets and satellites: formation – planets and satellites: gaseous planets }
\titlerunning{}
\maketitle

%
%-------------------------------------------------------------------

\section{Introduction}
\label{intro}
Molecules are present at each stage of star and planet formation, from molecular clouds to planetary atmospheres. Given the tight co-dependence of the chemical and physical/dynamical evolution of star and planet-forming regions, molecular abundances and abundance ratios are excellent tools for studying not only the chemistry but also the physical development of these regions. Molecular transitions, for example, are routinely used to measure the temperature and kinematics of gas in molecular clouds. Additionally, the chemical inventories built from the observation of these molecular transitions, provide critical clues on the evolution of interstellar chemistry. In particular, isotopic fractionation is a widely used tool to understand the reactions that govern interstellar chemistry as well as to follow the inheritance of molecules from interstellar clouds to planets \citep{caselli12, nomura23}. Isotopic fractionation is a set of chemical processes that distributes less abundant stable isotopes of a given element in molecules. The result of isotopic fractionation is a variation in the isotopic ratio in molecules with respect to cosmic elemental abundances (e.g., D/H $\sim$ 10$^{-5}$; \citealt{linsky03}) and Solar System values (e.g., $^{12}$C/$^{13}$C $\sim$ 89; \citealt{clayton04}). Such variations can be extremely large, as is the case with deuterium fractionation \citep{crapsi05, crapsi07}, where the D/H in molecules reaches 20$\%$ in molecular cloud cores.

The inheritance of material throughout the star and planet formation process is traced exceptionally well by deuterium fractionation (e.g., \citealt{ceccarelli14}). The enrichment in heavy-isotopes is driven by zero-point energy differences between lighter and heavier isotopologs. Isotopic fractionation is therefore effective at low temperatures, where differences between zero point energies are important \citep{roueff15, walmsley04}, and is therefore linked to formation in cold interstellar medium (ISM) conditions. Additionally, fractionation can be caused by isotope selective
self-shielding (e.g., \citealt{nomura23}). A synergetic approach that involves observations and modelling, has proven to be very successful to study inheritance in star formation \citep{cleeves14}. Observations of $ortho$- and $para$-H$_2$D$^+$ have allowed the derivation of the age of a cloud core forming a Sun-like star \citep{bruenken14}. Observing and modelling water and its deuterated isotopologs has established that a substantial fraction of the water in the Solar System is inherited from the pre-stellar core where the Sun formed \citep{cleeves14}. Even the inheritance of more complex molecules like methanol (CH$_3$OH) have been traced by its deuteration in star-forming regions as well as in comets \citep{droz22}, strongly suggesting inheritance of methanol from the pre-stellar phase \citep{lin23, spezzano26}.
However, the abundance of deuterated isotopologs, and consequent deuterium fraction, in extrasolar planets is still largely unconstrained. The first evidence of HDO, the deuterated isotopolog of water, in an exoplanetary atmosphere was recently reported by \citealt{gruebel26} towards the hot Jupiter WASP-39 b. 

Recent observations of $^{13}$CO towards a young accreting super-Jupiter \citep{ZhangEtal2021natYSES1bCarbon13, ZhangEtal2024ajYSES1bCOisotopicRatios} and towards a hot-Jupiter \citep{line21} showed that it is possible to study carbon fractionation in exoplanetary atmospheres. In \cite{ZhangEtal2021natYSES1bCarbon13} and \cite{line21}, the $^{12}$CO/$^{13}$CO observed in the atmosphere is $\sim$30, significantly lower than the elemental abundance ratio in the local interstellar medium (68, \citealt{milam05}) and in the Solar System (89, \citealt{clayton04}). Local variations of the $^{12}$C/$^{13}$C ratio (with respect to the value of 68) have often been observed in star-forming regions, and they depend on the physical properties of the gas, on the environment, and also on the molecule.  \cite{magahles18} derived a $^{12}$C/$^{13}$C ratio of 45 in HCN towards the starless core L1498. Large deviations from 68 have also been reported by \cite{jensen24}, who measure $^{12}$C/$^{13}$C ratios as low as 20-30 in HCN across a sample of starless and prestellar cores. These observational results are consistent with recent chemical models focusing on the evolution of the $^{12}$C/$^{13}$C ratio in young cores that show that the ratio varies significantly over time and depends on the local cosmic-ray ionization rate \citep{colzi20, loison20}. Low $^{12}$C/$^{13}$C ratios in larger molecules (CH$_3$CN and CH$_3$OH) have also been observed towards young protostars, suggesting that the large variations observed in molecular clouds before the formation of the protostar might be efficiently inherited in later stages of star-formation \citep{hsieh25, busch25}.
Variations of the $^{12}$C/$^{13}$C ratio across protoplanetary disks (the next evolutionary stage in star and planet formation) have been predicted for various molecules \citep{visser18} and observed for CO \citep{yoshida22}. \cite{yoshida22} measured the gas-phase $^{12}$CO/$^{13}$CO ratio across the TW Hya disk, showing a large variation across the disk (by more than a factor of 4). 

The $^{12}$CO/$^{13}$CO ratio in exoplanetary atmospheres is still poorly constrained and understood. 
Since its first detection with SINFONI (R = 4500) \citep{ZhangEtal2021natYSES1bCarbon13}, the $^{12}$CO/$^{13}$CO ratio was reevaluated using CRIRES+ ($R = 100\,000$) observations to be $\sim$88 \citep{ZhangEtal2024ajYSES1bCOisotopicRatios}, therefore consistent with the Solar System $^{12}$C/$^{13}$C ratio. Observations of the super Jupiter $\beta$ Pic b with CRIRES+ and GRAVITY+ ($R = 4000$) lead to values consistent with each other within error bars, and also consistent with the Solar System ratio \citep{vons26, gonz26}. \cite{ruffio26} used JWST to measure the $^{12}$CO/$^{13}$CO ratio in the atmosphere of three gas giants orbiting the same star (HR8799) and derived values of $\sim$30, $\sim$60, and $\sim$100. Detecting $^{13}$CO and reliably deriving the $^{12}$CO/$^{13}$CO ratio in exoplanet atmospheres remains particularly challenging because $^{13}$CO lines are faint, and often masked by dominant $^{12}$CO lines. Differences in data quality, such as high versus low spectral resolution or broad versus narrow wavelength coverage, combined with variations in atmospheric modeling choices, can lead to substantial uncertainties and systematics. Therefore, caution is required when interpreting these ratios. Nevertheless, given how effectively isotopic fractionation acts as a diagnostic in star-forming regions, where planets ultimately form, expanding this line of research to build a larger statistical sample is critical for unlocking their precise formation pathways. 

The observation of molecular spectra and the overall present-day chemistry of exoplanetary atmospheres provides valuable information on the formation of extrasolar planets as well as on their evolution \citep{mad19}. In particular, searching for chemical signatures that can link protoplanetary disks with exoplanetary atmospheres is crucial to understand the process of planet formation, the formation of our own planet within the Solar System evolution, and finally the availability of ingredients that can make a planet "habitable". Despite intensive efforts to characterize the atmospheres of exoplanets with transit and direct imaging techniques in the past decade, our knowledge on their chemical abundances is still relatively poor because such measurements are intrinsically very challenging, and there is yet no uniform survey of known objects. The C/O ratio has been predicted to pinpoint where the planet formed within the protoplanetary disk \citep{oberg11, helling14, novak20}. In a recent work, the current available measurements of C/O ratios in exoplanetary atmospheres were reviewed and the C/O diagnostic quality was assessed \citep{hoch23, khorshid23}. It was found that using the C/O ratio as an evolutionary tracer is not straightforward, and it is biased by the technique used as well as the spectral resolution used. Furthermore, the only feature that correlates with the C/O ratio is the mass of the planet (see Figure 12 in \citealt{hoch23}). Isotopic fractionation, alongside the C/O ratio, can be used to trace the evolution of material in disks and finally unveil chemical processes within the exoplanet atmosphere, i.e., inheritance from the disk vs. atmospheric chemical processes.

Isotopic fractionation has been proposed to be among the strongest signs of life that theoretically can be detected in a planet’s atmosphere \citep{neveu18}. Early life on Earth can be inferred from $^{12}$C/$^{13}$C measurements (e.g., \citealt{rothschild89}): variations in $^{12}$C/$^{13}$C ratios are affected by metabolic processes such as photosynthesis and chemosynthesis (e.g., \citealt{Mackenzie2006}), as well as by geophysical or chemical processes, e.g., degassing of basaltic magma \citep{mattey91} and chemical exchange in the protoplanetary disk \citep{woods09}. \cite{glidden22} assessed the usefulness of isotopologs as biosignature gases in exoplanetary atmospheres and concluded that measurements for the next few decades will not be able to detect biologically mediated fractionation. Nevertheless, disentangling the physical processes that drive carbon fractionation at different stages in the formation of planets is a key diagnostic tool to understand the formation of planets in different environments \citep{bergin26}, and it will assist in the far future when we can observe the biologically mediated fractionation. 
Even in an oxygen-rich exoplanet atmosphere, carbon may play a role in the kinetically or photochemically driven gas phase chemistry \citep{bilger13, bangera25} potentially opening chemical paths to complex molecules \citep{rimmer16,barth21}. Consequently, \cite{helling20} proposed the presence of two distinct ensembles of cloud particles: hydrocarbon hazes and mineral cloud particles.
Even slightly carbon-rich warm exoplanets would form clouds with a substantial fraction of carbon \citep{helling17} and would have an enormous opacity feedback as known from carbon-rich AGB stars (e.g., \citealt{fleischer91, woitke01}). 

YSES~1~b offers the opportunity to investigate atmospheric chemistry and isotopic fractionation in a young, directly imaged giant planet. Its youth and relatively high luminosity make it an excellent target for high signal-to-noise spectroscopic observations, enabling the detection of key molecular species and, potentially, their isotopologs. 
YSES~1 is a young (17 Myr-old) Sun analogue, located at a distance of 94.2$\pm$0.1 pc \citep{gaia21, kammerer2025}, hosting two substellar-companions, YSES~1~b and c \citep{bohn1, BohnEtal2020ApJYSES1planetsImaging}.
YSES~1~b and c are located at a projected
distance of 160 au and 320 au, with an estimated
mass of 14$\pm$3 M$_{Jup}$ and 6$\pm$1 M$_{Jup}$, respectively.  

In this paper, we determine the $^{12}$CO/$^{13}$CO ratio in YSES~1~b using GRAVITY at VLTI \citep{gravity2017}.
In Section 2 we present the observations and data reduction. The analysis is described in Section 3, and we discuss our results in Section 4. Our conclusions and future outlook are presented in Section 5. 

\begin{figure*}[t]
\centering
\includegraphics[width=\linewidth, clip]{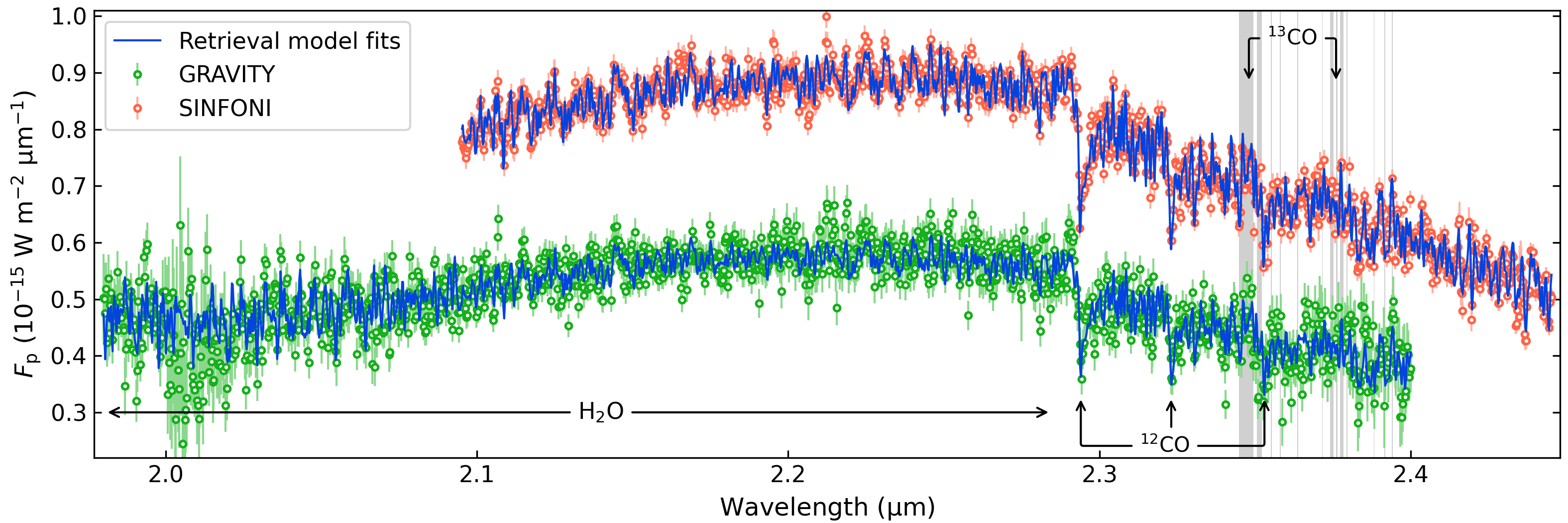}
\caption{YSES~1~b spectrum observed with GRAVITY (green markers with
  1$\sigma$ error bars) and SINFONI \citep[red,
    from][]{ZhangEtal2021natYSES1bCarbon13}.  The blue curves show the
  atmospheric-retrieval fit (median of posterior) to the
  observations. The black labels mark the wavelength regions where
  \ch{H2O}, \ch{^{12}CO}, and \ch{^{13}CO} have their largest impact
  on the observed spectrum.  The gray shaded areas further show the
  location of the strongest \ch{^{13}CO} lines.}
\label{fig:emission_spectra}
\end{figure*}

\section{Observations}
\label{observations}
YSES~1~b was observed in May and June 2024 with the GRAVITY instrument \citep{gravity2017} at the Very Large Telescope Interferometer (VLTI) at the European Southern Observatory’s (ESO’s) Paranal Observatory in Chile. The observational setup,
integration time, and ambient conditions for each of the high spectral resolution epochs can be found in Table~\ref{tab:gravity_observations}. All observations were part of program 113.26QU.001 (PI S.~Spezzano) and done in dual-field off-axis mode following the strategy outlined in \citet{gravity2020}. The off-axis mode had to be used because the companion is located at an angular separation of $\sim1.7\arcsec$ from the primary, too far for on-axis mode with the Unit Telescopes (UTs). To calibrate both the astrometry and the spectrum, a well-known binary star \citep[HD~123227,][]{nowak2024} was observed as a reference either before or after the observations of YSES~1~b. The astrometry of YSES~1~b has been presented in a separate paper \citep{roberts25}.
The spectra were extracted at the position of the planet (as obtained by the astrometry) and then co-added as described in \cite{kammerer2025}.

\begin{table*}
\caption{Summary of the GRAVITY observations of YSES~1~b presented in this work.}
\label{tab:gravity_observations}
\centering
\begin{tabular}{c c c c c c c}
\hline\hline
Date & Mode & $R$ & $N_\text{exp}$/$N_\text{f}$/$T_\text{f}$ & Airmass & $\tau_0$ [ms] & Seeing [\arcsec]\\
\hline
2024-05-30 & off$^a$ & 4000 & 6/4/100 & 1.32--1.37 & 3.60--4.70 & 0.62--0.96\\
2024-05-31 & off & 4000 & 2/4/100 & 1.34--1.35 & 3.72--4.24 & 0.58--0.70\\
2024-06-23 & off & 4000 & 6/4/100 & 1.31--1.36 & $\sim$2.26$^b$ &$\sim$2.10$^b$\\
2024-06-24 & off & 4000 & 4/4/100 & 1.31--1.32 & 2.01--2.50 & 0.69--0.85\\
2024-06-25 & off & 4000 & 6/4/100 & 1.31--1.34 & 1.98--3.07 & 0.59--0.82\\
2024-06-30 & off & 4000 & 12/4/100 & 1.32--1.50 & 3.74--6.96 & 0.56--0.80\\
\hline
\end{tabular}
\vspace{2mm}

\parbox{0.8\textwidth}{\footnotesize
\textit{Note:} $N_{\rm exp}$ is the number of exposures, $N_f$ is the
number of frames per exposure, and $T_f$ is the integration time per frame in seconds. $^a$ Off-axis dual field. $^b$ A problem with the DIMM (Differential Image Motion Monitor) during this night resulted in uncertain measurements.
}
\end{table*}

The GRAVITY data of YSES~1~b were reduced with the official ESO Reflex scripts, using version 1.6.4b1 of the ESO GRAVITY pipeline. The \texttt{run\_gravi\_astrored\_astrometry} Python script from the consortium Python tools\footnote{Available at \url{https://gitlab.obspm.fr/gravity-devs/gravi_tools}} was then used to further process the \texttt{astroreduced} files and extract the best fit companion relative astrometry and contrast spectra. This reduction step follows the general procedure outlined in Appendix A of \citet{gravity2020}. The companion contrast spectrum was then converted into a companion flux spectrum using a model spectrum of both the companion host star YSES~1 and the binary star reference HD~123227 as outlined in Appendix~C of \citet{kammerer2025}.

\begin{figure*}[t]
\centering
\includegraphics[width=\linewidth, clip]{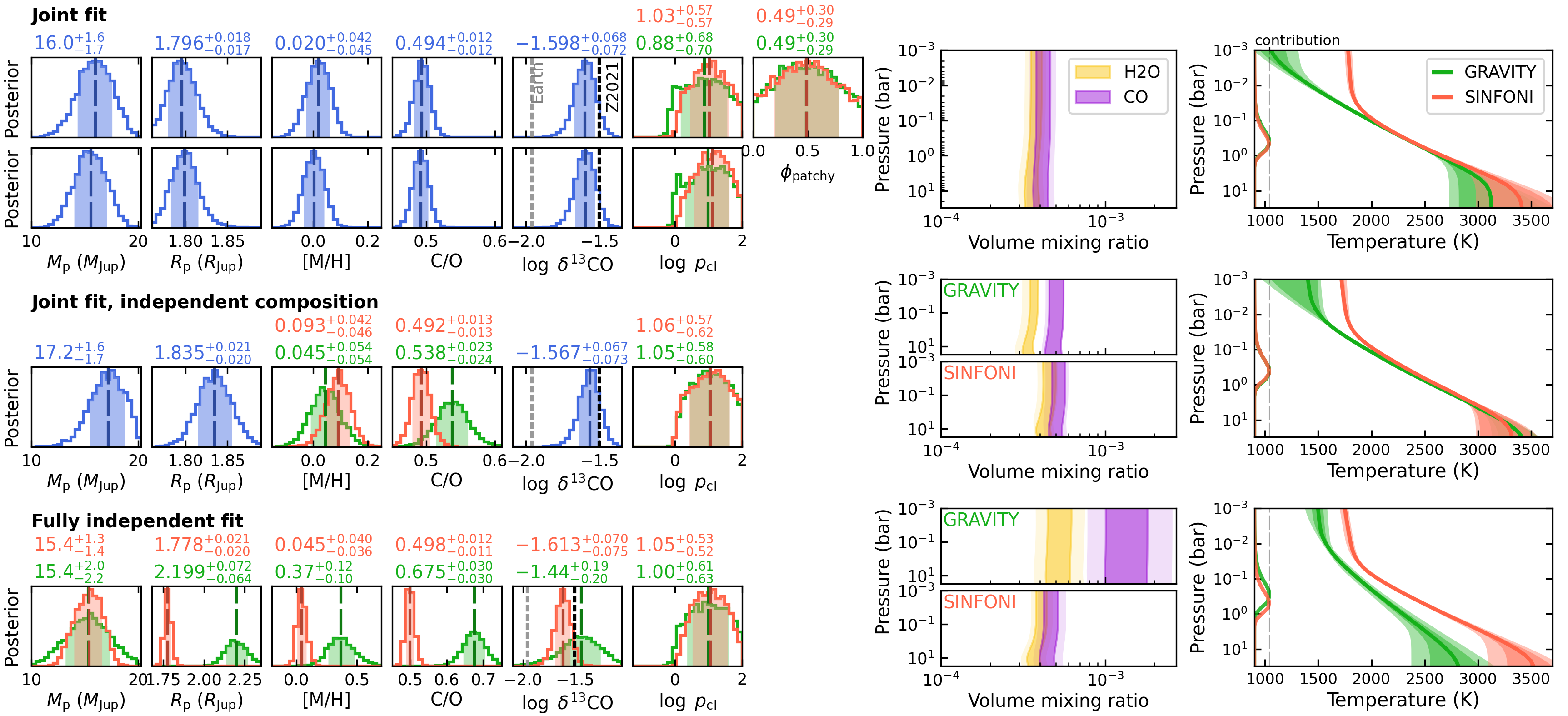}
\caption{YSES~1~b atmospheric retrieval characterization. {\bf Left:} marginal parameter posteriors under different retrieval configurations (labelled rows).  Posteriors are colour coded to denote parameters derived from GRAVITY (green), SINFONI (red), or a shared joint fit (blue).  Numbers above panels indicate the median and $1\sigma$ span of the posterior (also vertical dashed line and shaded area, respectively).  For $\delta\thirteen$, the additional vertical dashed lines mark the values for the Earth (gray) and from \citet{ZhangEtal2021natYSES1bCarbon13}.  The full list of free parameters is summarized in Table \ref{table:YSES1b_retrieval}.  {\bf Center:} retrieved volume-mixing-ratio abundances for \ch{H2O} and CO derived from the respective posteriors from the left panels.  Dark and light-shaded regions mark the $1\sigma$ and $2\sigma$ span of the VMR posterior at each pressure, respectively.  {\bf Right:} retrieved temperature profiles for the respective posteriors from the left panels.  The solid curve denotes the median temperature at each pressure for each instrument (see legend). The dark and light shaded areas denote the $1\sigma$ and $2\sigma$ span of the temperature posterior, respectively. The curves at the left edge of the panels show the pressure layers probed by the observations.}
\label{fig:emission_retrieval}
\end{figure*}

\section{Analysis}
\label{models}

\subsection{Atmospheric retrieval analysis}

To characterize the atmospheric properties of YSES~1~b, we employed the
open-source {\pyratbay} modeling framework
\citep{CubillosBlecic2021mnrasPyratBay, CubillosEtal2026mnrasPyratBay2}.  {\pyratbay} simultaneously
models bulk and atmospheric properties of YSES~1~b, which are then used
to generate the dayside-integrated flux spectrum under plane-parallel
radiative transfer.  Finally, the code employs nested-sampling
Bayesian posterior sampling to estimate the atmospheric properties of
YSES~1~b constrained by the observations
\citep{Skilling2004aipcNestedSampling, Skilling2006baNestedSampling}.
Atmospheric thermal and composition profiles are modeled as a function
of pressure using parametric profiles for the temperature
\citep{MadhusudhanSeager2009apjRetrieval}, and assuming thermochemical
and hydrostatic equilibrium.  To calculate the observed flux measured
at Earth we adopt a distance of 94.2 pc to the source
\citep{ZhangEtal2024ajYSES1bCOisotopicRatios}.
%% They cite Bohn 2020, but that paper says 94.6 instead!

The atmosphere is sampled in pressure from 100 to $10^{-8}$ bar with
61 layers.  At each layer, gas-phase abundances are computed
consistently with the temperature and given elemental composition
under thermochemical equilibrium, using the {\chemcat} package
\citep{CubillosEtal2026mnrasPyratBay2}.
The chemical network includes the main neutral and charged species
expected for the YSES~1~b atmosphere, accounting for the most abundant
carriers of H, He, C, O, N, Na, K, S, Si, Mg, Fe, Ti, V, and Cl.  The
elemental composition is modeled assuming scaled Solar abundances
{\citep{AsplundEtal2021aaTheSun}}, parametrized by the metallicity
[M/H] (an abundance scale factor for all metal elements) and the
carbon-to-oxygen ratio C/O (a scale factor for the carbon abundance
relative to oxygen).

The radiative-transfer calculation considers opacities from H$_2$ and
He Rayleigh scattering \citep{Kurucz1970saorsAtlas}, from H$_2$--H$_2$
and H$_2$--He collision-induced absorption
\citep{BorysowEtal1988apjH2HeRT, BorysowFrommhold1989apjH2HeOvertones,
  BorysowEtal1989apjH2HeRVRT, BorysowEtal2001jqsrtH2H2highT,
  Borysow2002jqsrtH2H2lowT, JorgensenEtal2000aaCIAH2He}, and from
line-by-line sampled molecular absorption by CO
\citep{LiEtal2015apjsCOlineList}, and \ch{H2O}
\citep{PolyanskyEtal2018mnrasPOKAZATELexomolH2O}.  We also considered
opacity contributions from \ch{CO2}
\citep{RothmanEtal2010jqsrtHITEMP}, \ch{CH4}
\citep{HargreavesEtal2015apjHotCH4}, \ch{H2S}
\citep{ChubbEtal2018jqsrtExomolH2S}, and \ch{NH3}
\citep{ColesEtal2019mnrasNH3coyuteExomol,
  YurchenkoEtal2024mnrasExomolNH3coyute}, but found that they do not
significantly impact the results.  The impact of
clouds was included $via$ a grey (wavelength-independent) cloud top layer at which
the atmosphere becomes instantly opaque.  This cloud model is
parametrized by its cloud-top pressure ($p_{\rm cl}$/bar) and a cloud-coverage fraction ($\phi_{\rm patchy}$) partitioning the model between a cloud-free and cloudy atmosphere \citep{LineParmentier2016apjPartialClouds}.  The
opacities (as well as the radiative-transfer calculations) were
sampled at a nominal resolution of $R = 100\,000$, sufficient to sample
well the molecular line transitions.
%%%
Then, to match the high-resolution synthetic spectrum to the observing
conditions, the code convolves the spectra with a Gaussian kernel
corresponding to the resolving power of the instrument ($R = 4000$), Doppler-shifts the wavelength according to the system radial
velocity, and interpolates at the observed wavelengths.
%%%
To ensure that the choice of sampling resolution does not impact
the results, we also tested simulations at a much higher resolution of
$R = 500\,000$, finding no major differences in the outcome.

\subsection{Isotopic-ratio modeling}

To explore and retrieve non-terrestrial \ch{^{12}CO/^{13}CO} isotopic
ratios on YSES~1~b, we developed new modeling functionality into
the {\pyratbay} package.
% line sampling
We first extended the line-sampling routine to enable the extraction
of individual isotopes from an input line-by-line file, e.g., from
Exomol or HITRAN data \citep{TennysonEtal2024jqsrtExomol2024,
  GordonEtal2026jqsrtHITRAN2024}.  Contrary to what is commonly assumed, in this case the output cross sections are not weighted by the terrestrial isotopic ratios. 
% modeling
Then at the modeling stage, users can define free parameters that set
the isotopic-fraction of these cross-section inputs.  These parameters
can either adopt numeric values set by the user (e.g.,
$\log\delta^{13}{\rm CO}$$^*$\blfootnote{$^*$$\delta^{13}{\rm CO} =(^{13}{\rm CO}/[^{13}{\rm CO}+^{12}$CO])} = -1.9) or work as ``filler'' values of
other isotopes, intended for the most abundant isotope of a given
species (e.g., $\delta^{12}{\rm CO} = 1 - \delta^{13}{\rm CO} -
\delta$C$^{18}$O).  This provides a fully customizable framework to
model isotopic ratios, in conjunction with other physical properties,
whether used in forward modeling or retrieval analyses.

\subsection{YSES~1~b atmospheric retrievals}

Our basis retrieval setup for YSES~1~b includes a total of {\bf up to 14  astrophysical} free parameters: six for the temperature profile, one for the radial-velocity Doppler shift, two for the mass and radius of the planet ($M_{\rm p}$ and $R_{\rm p}$), two for the composition ([M/H] and C/O), one for the isotopic fraction of {\thirteen} (leaving $\delta\twelve$ as the filler remaining isotopic fraction), and two for the cloud top pressure ($p_{\rm cl}, \phi_{\rm patchy}$).  All free parameters have uniform priors except for the mass, which has a Gaussian prior of $14\pm3~M_{\rm Jup}$ from \cite{BohnEtal2020ApJYSES1planetsImaging}.
The retrievals also include one additional instrumental error-inflation free parameter (a multiplicative scaling factor to the data uncertainties $\sigma'_i = S \sigma_i$), thus accounting for a plausible error underestimation.
In {\pyratbay}, the posterior sampling is handled by the \textsc{mc3} package \citep{CubillosEtal2017apjRednoise}, using the multinest nested-sampling algorithm \citep[$via$ \textsc{pymultinest},][]{FerozEtal2009mnrasMultiNest,   BuchnerEtal2014aaBayesianXrayAGN} with 1000 live points.

% Independent analyses
We applied the atmospheric retrieval analysis to our GRAVITY observations, but also to the publicly available SINFONI spectrum from \cite{ZhangEtal2021natYSES1bCarbon13}.  This presented three key advantages.  First, it allowed us to validate our newly developed isotopic-ratio retrieval scheme.  Second, it enabled statistical comparisons between the two instruments, which observed with overlapping spectroscopic bands at similar resolving powers (Fig.\ \ref{fig:emission_spectra}).  Finally, it enabled an exploration of temporal variability of YSES~1~b between the two observations (5 years apart).
As seen in Fig.\ \ref{fig:emission_spectra}, there is a discrepancy between the GRAVITY and SINFONI flux levels. The photometric calibration of GRAVITY off-axis spectra has been shown to be affected by significant systematics, stemming from fiber injection losses, changed conditions between the observations of science and calibration data, and the modeling of the swap calibrator spectra themselves \citep{kammerer2025}. Therefore, we scaled the GRAVITY flux $via$ a constant multiplicative factor of 1.53 to match that of SINFONI prior to the atmospheric retrieval analyses.

Our atmospheric retrieval analysis of the SINFONI data is in agreement with the previous analysis from \citet{ZhangEtal2021natYSES1bCarbon13}.  That is, a spectrum dominated by \ch{H2O} and CO absorption (Fig.\ \ref{fig:emission_spectra}) leading to a Solar composition with a C/O=0.5, and a non-inverted thermal structure (Fig.\ \ref{fig:emission_retrieval}, Table \ref{table:YSES1b_retrieval}).  Importantly, we found a CO
isotopic fraction of $\log\delta\thirteen = -1.61\pm0.08$ ($^{12}$CO/$^{13}$CO  = 40$^{+8}_{-7}$), which reproduces that of \citet{ZhangEtal2021natYSES1bCarbon13} within $1\sigma$ uncertainties.

The atmospheric retrieval analysis of GRAVITY provides an independent detection of an enhanced $\log\delta\thirteen = -1.44\pm0.20$ ($^{12}$CO/$^{13}$CO  = 26$^{+16}_{-10}$). The value is consistent, within the 90$\%$ confidence error bars, with that derived by \cite{ZhangEtal2021natYSES1bCarbon13}, corresponding to a sub-Solar value.  The rest of the
physical properties derived from GRAVITY are qualitatively consistent
with that of SINFONI, although with higher metallicities and C/O ratio
and lower overall temperatures (Fig.\ \ref{fig:emission_retrieval},
Table \ref{table:YSES1b_retrieval}).  Most notable, the planetary
radii derived from GRAVITY and SINFONI differ by $0.42\pm0.07~R_{\rm
  Jup}$, this is a disagreement of about 25\%. While this is not physically plausible, correlations can
arise when modeling absolute fluxes from a point source, given the
degeneracy between emitting area (proportional to the planet radius)
and intensity (dependent on the atmospheric properties). Accurate planetary radii for young planetary systems are needed to constrain evolutionary models of exoplanets, in particular, if there are clouds in the planetary atmosphere \citep{poser24}. To determine whether discrepancies remain while performing physically
consistent atmospheric analyses of the data, we devised a series of GRAVITY--SINFONI joint-fit retrievals.
%%%
In the joint retrievals, GRAVITY and SINFONI shared the parameters not
expected to vary from epoch to epoch ($M_{\rm p}$, $R_{\rm p}$, and
{\thirteen}).  In contrast, instrumental error scaling and parameters prone to temporal variation
were fit independently for each instrument (temperature profile and
cloud coverage).  Finally, for the atmospheric composition ([M/H] and
C/O), we considered both shared and independent retrieval
configurations.

% joint-fit 13CO
Figure \ref{fig:emission_retrieval} and Table
\ref{table:YSES1b_retrieval} summarize the retrieval results. All retrieval configurations produced appropriate fits to the data, resulting in negligible instrumental error inflation for SINFONI and an error scaling factor of $\sim$13\% for GRAVITY. This is consistent with the reduced $\chi^2$ of 1.12 found when fitting the data without error-scaling free parameters. We found the retrieved cloud patchy fractions having a negligible impact on the results, remaining largely unconstrained (Fig.\ \ref{fig:emission_retrieval}, top two rows). Thus, we focus the remaining of the discussion on the models without a patchy fraction parameter.
Regardless of the retrieval configuration, both instruments point to a
{\thirteen} isotopic ratio consistently sub-Solar.  The
retrieval with joint-fit abundances return a $\log\delta\thirteen=-1.60\pm0.07$ ($^{12}$CO/$^{13}$CO  = 39 $^{+7}_{-6}$).  Given the priors adopted for this model, Bayesian model comparison analyses using nested-sampling evidences ($E$) show a decisive detection of {\thirteen} ($\Delta\ln E = 23.2$ compared to a retrieval without {\thirteen} absorption).
When comparing to a retrieval model with {\thirteen/\twelve} fixed at the terrestrial values, we obtain positive to substantial evidence $\Delta\ln E = 1.85$ in favor of the {\thirteen} enrichment \citep{Raftery1995BIC, ThorngrenEtal2026apjsBayesModelComparison}.

% joint-fit composition
The joint-fit retrievals find an atmospheric composition consistent with Solar metallicity and a carbon-to-oxygen ratio slightly below Solar.  Interestingly, the C/O values found by GRAVITY and SINFONI differ when the composition is fit independently.  The GRAVITY data leads to a larger C/O = $0.54\pm0.02$ compared to that of SINFONI of C/O = $0.49\pm0.01$ (a 1.6$\sigma$ difference).  This results in a higher CO/\ch{H2O} ratio, manifesting as stronger CO absorption features in the GRAVITY spectrum. 
This scatter could reflect systematic differences between the instruments used or it could also indicate genuine atmospheric variability due to the presence of clouds affecting the retrieved
abundances differently at each epoch \citep{helling19, helling23}. Indeed, CRIRES+ observations of the target in 2023 suggest a different C/O ratio than that of SINFONI or GRAVITY \citep[C/O = $0.57\pm0.01$,][]{ZhangEtal2024ajYSES1bCOisotopicRatios}. The C/O ratio in atmospheric regions forming oxygen-rich silicate clouds may increase the overall C/O ratio by up to 0.2 \citep{helling19CO}. Variability in the location of the cloud forming regions, causes fluctuations in the C/O ratio as well. If the observations are stemming from cloud-forming region, then the total atmospheric C/O budget that includes the oxygen atoms in the clouds may be even lower than what is retrieved without accounting for cloud formation. 
Atmospheric retrieval analyses are often afflicted by severe degeneracies; disentangling these possibilities will require dedicated, repeated observations with the same instrument at different times, which would isolate temporal atmospheric variability from instrumental systematics.
%\textbf{This scatter, also seen if we consider the CRIRES+ observations (C/O = $0.57\pm0.01$, \citealt{ZhangEtal2024ajYSES1bCOisotopicRatios}), could reflect systematic differences between the instruments used, but it could also indicate genuine atmospheric variability, for instance due to the presence of clouds affecting the retrieved abundances differently at each epoch. Disentangling these possibilities will require dedicated, repeated observations with the same instrument at different times, which would isolate temporal atmospheric variability from instrumental systematics.}
For robustness, we also tested a joint-fit
retrieval configuration adopting the free-chemistry approach, where
volume mixing ratios of species are direct fitting parameters.  The
free-chemistry retrieval returned posteriors consistent with the
equilibrium-chemistry retrievals (Table \ref{table:YSES1b_retrieval}). We cross-correlated the data residuals with the $^{13}$CO model template, and we can recover the signal at the strength predicted by the retrieval for SINFONI, while the results for GRAVITY are not constraining, see Fig.~\ref{fig:CCF}. As expected given the spectral resolution of the observations presented here, cross-correlation has a considerably less constraining power than the full retrieval framework.

\begin{figure}[t]
\centering
\includegraphics[width=\linewidth, clip]{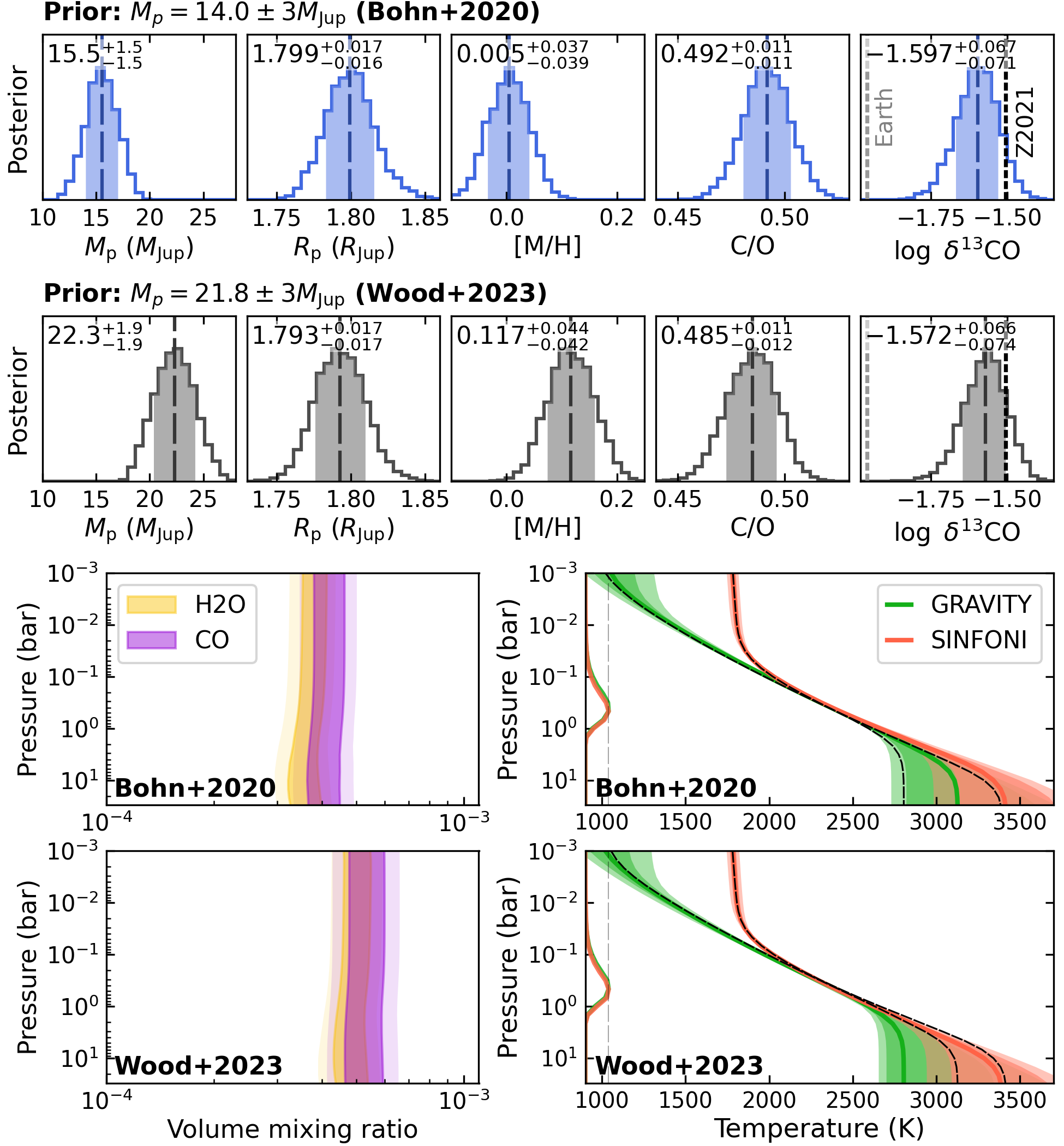}
\caption{YSES~1~b joint-fit atmospheric retrieval comparing two adopting mass priors. The top panels show the retrieval marginal posteriors for the mass, radius, and composition parameters assuming a mass prior from \citet[][in blue]{BohnEtal2020ApJYSES1planetsImaging} and from \citet[][in black]{WoodEtal2023ajTHYME9}.  Values in each panel denote the median and $1\sigma$ span of the posterior (vertical dashed line and shaded area, respectively). The bottom-left panels show the corresponding abundance posteriors of \ch{H2O} and CO ($1\sigma$ and $2\sigma$ credible regions). The bottom-right panels show the thermal-structure posteriors for each observation (same as in Fig.\ \ref{fig:emission_retrieval}).  The black dashed lines denote the median profile of the alternative mass prior (\citeauthor{WoodEtal2023ajTHYME9} values in \citeauthor{BohnEtal2020ApJYSES1planetsImaging} panel, and vice versa). The full set of parameters is listed in Table \ref{table:YSES1b_mass}.}
\label{fig:mass_retrieval}
\end{figure}

Finally, we studied the impact of our prior assumptions on the retrieved atmospheric properties, namely the mass of YSES~1b. A more recent analysis by the TESS Hunt for Young and Maturing Exoplanets (THYME) found that YSES~1 likely belongs to the 27-Myr-old MELANGE-4 association \citep{WoodEtal2023ajTHYME9}, as opposed to the younger Lower Centaurus-Crux population. This older age results in a significantly larger mass for the object ($21.8\pm 3 M_{\rm Jup}$) than the value previously derived by \citet{BohnEtal2020ApJYSES1planetsImaging}.
Thus, adopting our joint-fit configuration, we performed an additional atmospheric retrieval analysis assuming a Gaussian mass prior from \citet{WoodEtal2023ajTHYME9}.  Figure \ref{fig:mass_retrieval} and Table \ref{table:YSES1b_mass} compare the retrieval posteriors for each mass prior assumption.
%%%
As expected, we see that the mass posteriors largely follow the priors.  The choice of prior has a negligible impact on the retrieved radius, carbon-to-oxygen ratio, and {\deltathirteen}. Only the atmospheric metallicity shows a significant variation toward a slightly super-solar abundance for the higher-mass prior (a $2\sigma$ difference).  Likewise, the derived thermal structure and cloud coverage also remains consistent at the $1\sigma$ level regardless of the selected mass prior.

\section{Discussion}
The $^{12}\mathrm{CO}/^{13}\mathrm{CO}$ ratios derived in Section 3 are all substantially lower than the canonical bulk Solar System value of 89. Although \cite{clayton04} do not quote an uncertainty on this value, we adopt an uncertainty of $\pm$ 1 following \cite{milam05}. Relative to this reference value, our measurements show a significant enrichment in $^{13}\mathrm{C}$ compared with the bulk Solar System composition.
To assess the robustness of our analysis, we applied the same methodology to two independent datasets obtained approximately five years apart using different instruments, SINFONI and GRAVITY. The spectral resolutions of the two datasets are comparable ($R = 4500$ and $4000$ for SINFONI and GRAVITY, respectively), thus enabling a consistent analysis. This approach served two purposes. First, it allowed us to verify that our analysis reproduces the results reported by Zhang et al. (2021) when applied to the SINFONI dataset. Second, it provided an opportunity to investigate whether any measurable variability is present in the spectra or in the derived isotopic ratios over a baseline of approximately five years. The consistency of the results obtained from the two datasets demonstrates the reproducibility of our analysis and the stability of the observed spectral features on multi-year timescales. 

\citealt{ZhangEtal2024ajYSES1bCOisotopicRatios} presented new high-resolution CRIRES+ observations of YSES~1~b and revisited the carbon isotopic composition previously derived from SINFONI observations. Using CRIRES+ data, they confirmed the detection of $^{13}\mathrm{CO}$ at high significance, but retrieved a substantially higher $^{12}\mathrm{CO}/^{13}\mathrm{CO}$ ratio (88 $\pm$ 13), consistent with the Solar System value and the host star isotopic composition (66$\pm$5). \cite{ZhangEtal2024ajYSES1bCOisotopicRatios} investigated the origin of this discrepancy by reanalysing the SINFONI observations with their updated retrieval framework. They found that the difference was not caused by the retrieval methodology, as the SINFONI analysis continued to favour a lower $^{12}\mathrm{CO}/^{13}\mathrm{CO}$ ratio. Instead, the discrepancy appeared to be driven by differences in the $^{13}\mathrm{CO}$ absorption features, with the SINFONI spectrum showing a stronger $^{13}\mathrm{CO}$ signature than the CRIRES+ spectrum. The authors discussed possible instrumental or data-dependent effects, while noting that the origin of the discrepancy remained unresolved.

Our analysis provides an independent test of these results using GRAVITY observations obtained approximately five years after the SINFONI observations. Applying the same analysis framework to the GRAVITY data, we recover a $^{12}\mathrm{CO}/^{13}\mathrm{CO}$ ratio consistent with the value derived from the SINFONI observations of \cite{ZhangEtal2021natYSES1bCarbon13}. The agreement between the SINFONI and GRAVITY results, despite differences in instrument and observing epoch, supports the robustness of the low $^{12}\mathrm{CO}/^{13}\mathrm{CO}$ ratio. Furthermore, the consistency between observations separated by approximately five years indicates that no significant variability in the retrieved carbon isotopic composition is detected over this timescale.

Recent observations of a directly imaged exoplanet indicate that atmospheric variability may occur. \cite{vons26} reported tentative flux variability in $\beta$ Pictoris b during a $\sim$7 hour GRAVITY+ observing sequence, with an amplitude of approximately 1.4$^{+0.6}_{-0.7}\%$, potentially linked to rotational modulation by atmospheric inhomogeneities such as clouds or chemical variations. However, the authors found no evidence for variability in the retrieved $^{12}\mathrm{CO}/^{13}\mathrm{CO}$ ratio.

\section{Summary and Conclusions}
We report the detection of $^{13}$CO in the atmosphere of YSES~1~b using GRAVITY with a resolution of 4000. We retrieve a sub-Solar $^{12}$CO/$^{13}$CO ratio of $\sim$39, consistent with previous results using SINFONI (R = 4500, \citealt{ZhangEtal2021natYSES1bCarbon13}), but not consistent with the $^{12}$CO/$^{13}$CO ratio derived using CRIRES+ ($R = 100\,000$). The $^{12}$CO/$^{13}$CO ratio is lower than the stellar value of 66$\pm$5 derived in YSES~1 by \cite{ZhangEtal2024ajYSES1bCOisotopicRatios}. The CRIRES+ wavelength coverage used in \cite{ZhangEtal2024ajYSES1bCOisotopicRatios} for the $^{13}$CO detection span 2.064-2.472 $\mu$m ($\sim$0.4 $\mu$m) in five spectral orders, covering only $\sim$0.20 $\mu$m of this span. On the other end, GRAVITY covers the full K-band, from 1.98 to 2.4 $\mu$m.
While high spectral resolution resolves individual lines, narrow spectral coverage might have effects on the assessment of line blending due to main atmospheric components (such as CH$_4$ and H$_2$O). The impact that the interplay of spectral coverage and spectral resolution have on the $^{12}$CO/$^{13}$CO should be explored in future studies. 

The atmospheric C/O ratio and the $^{12}\mathrm{C}/^{13}\mathrm{C}$ ratio have been proposed as complementary tracers of giant planet formation pathways \citep{helling14, bergin26}. The C/O ratio primarily reflects the relative contribution of gas and solids accreted during planet formation, but the observable value will be affected by the cloud formation inhomogeneously across the planetary globe (e.g., Fig 13 in \citealt{helling16}, Fig. 10 in \citealt{helling20}, \citealt{helling19, helling21}). Planets forming beyond volatile snowlines and accreting substantial amounts of icy solids are expected to show altered C/O ratios compared with the host star, whereas planets dominated by gas accretion may retain stellar-like C/O values. However, the interpretation of C/O is degenerate because the final atmospheric composition depends on the location of formation, the timing of gas and planetesimal accretion, migration, and subsequent atmospheric evolution, and most prominently, on the cloud formation at the time of observing the planet.

The $^{12}\mathrm{C}/^{13}\mathrm{C}$ ratio traces the isotopic composition of the carbon reservoir incorporated into the planet that is visible in the atmosphere. Low $^{12}\mathrm{C}/^{13}\mathrm{C}$ ratios with respect to the ISM are consistent with enrichment in $^{13}$C-bearing material that can be produced by isotope-selective chemistry. However, the connection between atmospheric $^{12}\mathrm{C}/^{13}\mathrm{C}$ and formation location remains uncertain because isotope fractionation processes, radial mixing, and the relative contributions of gas and solids can modify the original disk signature.
The interpretation of these key chemical features requires coupling atmospheric measurements with models of disk chemistry, planet migration, and cloud formation \citep{helling14}.
Chemical modelling of carbon fractionation from star-forming regions to exoplanetary atmospheres will be crucial to assess the relevance of these tools, and deriving fundamental conclusions on the process of planet formation. Chemical models play a crucial role in the interpretation of abundance ratios. For example, in the framework of understanding C/O ratios, it has been shown that cloud formation increases the C/O ratio by incorporating oxygen molecules into silicates like Mg$_2$SiO$_4$ \citep{helling14}. Carbon fractionation chemistry provides a novel view into planet formation. Although the link between atmosphere and bulk composition is not straightforward, the chemical composition of planet atmospheres is highly complementary to bulk planetary parameters as it relates to the composition of the planetary building blocks in the protoplanetary disk, be it planetesimals, pebbles, or gas. The synergy between observations and state-of-the-art chemical modelling will establish molecular abundance and isotopic ratios as robust astrophysical tools for understanding the origin and diversity of planetary systems.
\

\begin{acknowledgements}
We thank the anonymous referee for the careful review and insightful suggestions.
We gratefully acknowledge the support of the Max Planck Society. S.L. acknowledges the support of the French Agence Nationale de la Recherche (ANR-21-CE31-0017, ExoVLTI).

\end{acknowledgements}
%\phantom{-}
{
\renewcommand{\arraystretch}{1.5}
\renewcommand{\tabcolsep}{0.19cm}
\begin{landscape}
\begin{table}[p]
\centering
\caption{Atmospheric-retrieval posteriors of YSES-1b from GRAVITY and SINFONI observations}
\label{table:YSES1b_retrieval}
\strut\hfill
%\begin{tabular*}{\linewidth} {@{\extracolsep{\fill}} lccccccc}
\begin{tabular} {lcrlrlrlrlrl}
\hline
\hline
    &
    & \multicolumn{2}{c}{Joint-VMR patchy clouds}
    & \multicolumn{2}{c}{Joint-VMR cloudy}
    & \multicolumn{2}{c}{Joint $M_{\rm p}$, $R_{\rm p}$, $\delta^{13}$CO}
    & \multicolumn{2}{c}{Joint-fit free-chemistry}
    & \multicolumn{2}{c}{Independent fits}    \\
Parameter                   & Prior                  &  GRAVITY & SINFONI   &  GRAVITY & SINFONI  &  GRAVITY & SINFONI  &  GRAVITY & SINFONI  &  GRAVITY & SINFONI  \\
\hline
RV (km\,s$^{-1}$)           & $\mathcal U(-30, 30)$      & \gravity{$21.7^{+1.1}_{-1.1}$}      & \sinfoni{$-0.74^{+0.53}_{-0.50}$}    & \gravity{$21.8^{+1.1}_{-1.1}$}      & \sinfoni{$-0.72^{+0.48}_{-0.48}$}    & \gravity{$21.7^{+1.1}_{-1.1}$      }  &  \sinfoni{$-0.69^{+0.52}_{-0.52}$   } & \gravity{$21.8^{+1.1}_{-1.2}$}         & \sinfoni{$-0.73^{+0.52}_{-0.50}$}     & \gravity{$21.4^{+1.3}_{-1.3}$}          & \sinfoni{$-0.77^{+0.45}_{-0.47}$}      \\
$\log\ p_1$ (bar)           & $\mathcal U(-9.0, 2.0)$    & \gravity{$-2.89^{+0.36}_{-0.37}$}   & \sinfoni{$-1.35^{+0.08}_{-0.09}$}    & \gravity{$-2.78^{+0.34}_{-0.38}$}   & \sinfoni{$-1.40^{+0.08}_{-0.08}$}    & \gravity{$-2.19^{+0.37}_{-0.69}$   }  &  \sinfoni{$-1.44^{+0.10}_{-0.12}$   } & \gravity{$-2.88^{+0.41}_{-0.41}$}      & \sinfoni{$-1.317^{+0.072}_{-0.076}$}  & \gravity{$-2.00^{+0.28}_{-0.32}$}       & \sinfoni{$-1.350^{+0.075}_{-0.088}$}   \\
$\log\ p_2$ (bar)           & $\mathcal U(-9.0, 2.0)$    & \gravity{$-7.91^{+0.89}_{-0.66}$}   & \sinfoni{$-3.87^{+0.61}_{-0.63}$}    & \gravity{$-8.14^{+0.65}_{-0.53}$}   & \sinfoni{$-3.01^{+0.33}_{-0.37}$}    & \gravity{$-7.0^{+1.3}_{-1.1}$      }  &  \sinfoni{$-5.6^{+1.2}_{-1.3}$      } & \gravity{$-7.93^{+0.87}_{-0.65}$}      & \sinfoni{$-4.23^{+0.65}_{-0.66}$}     & \gravity{$-7.3^{+1.4}_{-1.1}$}          & \sinfoni{$-6.36^{+0.73}_{-0.90}$}      \\
$\log\ p_3$ (bar)           & $\mathcal U(-2.0, 2.0)$    & \gravity{$0.44^{+0.78}_{-0.35}$}    & \sinfoni{$0.93^{+0.35}_{-0.35}$}     & \gravity{$0.69^{+0.72}_{-0.47}$}    & \sinfoni{$0.87^{+0.31}_{-0.31}$}     & \gravity{$1.12^{+0.49}_{-0.51}$    }  &  \sinfoni{$1.08^{+0.49}_{-0.50}$    } & \gravity{$0.50^{+0.74}_{-0.37}$}       & \sinfoni{$0.95^{+0.35}_{-0.35}$}      & \gravity{$1.15^{+0.53}_{-0.59}$}        & \sinfoni{$1.14^{+0.32}_{-0.33}$}       \\
$a_1$                       & $\mathcal U(0.75, 2.0)$    & \gravity{$1.50^{+0.27}_{-0.28}$}    & \sinfoni{$1.58^{+0.22}_{-0.20}$}     & \gravity{$1.54^{+0.23}_{-0.24}$}    & \sinfoni{$1.60^{+0.20}_{-0.19}$}     & \gravity{$1.47^{+0.32}_{-0.33}$    }  &  \sinfoni{$1.41^{+0.32}_{-0.26}$    } & \gravity{$1.47^{+0.28}_{-0.29}$}       & \sinfoni{$1.60^{+0.21}_{-0.19}$}      & \gravity{$1.53^{+0.29}_{-0.30}$}        & \sinfoni{$1.032^{+0.077}_{-0.059}$}    \\
$a_2$                       & $\mathcal U(0.02, 2.0)$    & \gravity{$0.343^{+0.018}_{-0.028}$} & \sinfoni{$0.235^{+0.023}_{-0.024}$}  & \gravity{$0.351^{+0.015}_{-0.018}$} & \sinfoni{$0.202^{+0.016}_{-0.015}$}  & \gravity{$0.335^{+0.029}_{-0.037}$ }  &  \sinfoni{$0.299^{+0.038}_{-0.041}$ } & \gravity{$0.345^{+0.018}_{-0.025}$}    & \sinfoni{$0.245^{+0.023}_{-0.023}$}   & \gravity{$0.414^{+0.037}_{-0.048}$}     & \sinfoni{$0.311^{+0.028}_{-0.023}$}    \\
$T_0$ (K)                   & $\mathcal U(400, 2000)$    & \gravity{$905.4^{+168.9}_{-167.5}$} & \sinfoni{$1730.3^{+26.4}_{-28.0}$}   & \gravity{$973.4^{+163.8}_{-186.9}$} & \sinfoni{$1729.6^{+24.3}_{-25.8}$}   & \gravity{$1263.4^{+143.7}_{-292.1}$}  &  \sinfoni{$1666.0^{+38.2}_{-47.9}$  } & \gravity{$902.3^{+201.0}_{-171.3}$}    & \sinfoni{$1735.5^{+23.7}_{-26.1}$}    & \gravity{$1436.2^{+54.6}_{-65.8}$}      & \sinfoni{$1624.3^{+29.4}_{-29.6}$}     \\
$M_{\rm p}$ ($M_{\rm Jup}$) & $\mathcal N(14.0, 3.0)$    & \joint{$16.0^{+1.6}_{-1.7}$}                                               & \joint{$15.6^{+1.5}_{-1.5}$}                                               & \joint{$17.2^{+1.5}_{-1.7}$}                                                  & \joint{$15.9^{+1.6}_{-1.6}$}                                                   & \gravity{$15.4^{+1.9}_{-2.2}$}          & \sinfoni{$15.4^{+1.2}_{-1.4}$}         \\
$R_{\rm p}$ ($R_{\rm Jup}$) & $\mathcal U(1.0, 3.5)$     & \joint{$1.796^{+0.018}_{-0.017}$}                                          & \joint{$1.799^{+0.017}_{-0.016}$}                                          & \joint{$1.835^{+0.021}_{-0.020}$ }                                            & \joint{$1.797^{+0.018}_{-0.017}$}                                              & \gravity{$2.200^{+0.071}_{-0.063}$}     & \sinfoni{$1.778^{+0.021}_{-0.019}$}    \\
{[M/H]}                     & $\mathcal U(-2.0, 2.5)$    & \joint{$0.021^{+0.042}_{-0.045}$}                                          & \joint{$0.005^{+0.037}_{-0.038}$}                                          & \gravity{$0.045^{+0.054}_{-0.053}$ }  &  \sinfoni{$0.092^{+0.043}_{-0.045}$ } & \joint{$\cdots$}                                                               & \gravity{$0.37^{+0.12}_{-0.10}$}        & \sinfoni{$0.045^{+0.039}_{-0.036}$}    \\
C/O                         & $\mathcal U(0.01, 0.95)$   & \joint{$0.494^{+0.011}_{-0.012}$}                                          & \joint{$0.492^{+0.011}_{-0.011}$}                                          & \gravity{$0.538^{+0.023}_{-0.024}$ }  &  \sinfoni{$0.493^{+0.013}_{-0.014}$ } & \joint{$\cdots$}                                                               & \gravity{$0.676^{+0.030}_{-0.030}$}     & \sinfoni{$0.499^{+0.012}_{-0.011}$}    \\
$\log\,{\rm VMR}_{\rm H2O}$ & $\mathcal U(-12.0, -0.3)$  & \joint{$-1.597^{+0.068}_{-0.074}$}                                         & \joint{$-1.598^{+0.066}_{-0.069}$}                                         & \joint{$\cdots$}                                                              & \gravity{$-3.409^{+0.036}_{-0.037}$}   & \sinfoni{$-3.409^{+0.036}_{-0.037}$}  & \gravity{$\cdots$}                     & \sinfoni{$\cdots$}                      \\
$\log\ {\rm VMR}_{\rm CO}$  & $\mathcal U(-12.0, -0.3)$  & \joint{$\cdots$}                                                           & \joint{$\cdots$}                                                           & \joint{$\cdots$}                                                              & \gravity{$-3.360^{+0.047}_{-0.046}$}   & \sinfoni{$-3.360^{+0.047}_{-0.046}$}  & \gravity{$\cdots$}                     & \sinfoni{$\cdots$}                      \\
$\log\delta^{13}$CO         & $\mathcal U(-3.0, -0.3)$   & \joint{$\cdots$}                                                           & \joint{$\cdots$}                                                           & \joint{$-1.567^{+0.067}_{-0.073}$}                                            & \joint{$-1.595^{+0.070}_{-0.076}$}                                             & \gravity{$-1.44^{+0.18}_{-0.20}$}       & \sinfoni{$-1.613^{+0.069}_{-0.077}$}   \\
$\log\ p_{\rm cl}$ (bar)    & $\mathcal U(-5.0, 2.0)$    & \gravity{$0.90^{+0.66}_{-0.71}$}    & \sinfoni{$1.04^{+0.55}_{-0.58}$}     & \gravity{$0.98^{+0.62}_{-0.70}$}    & \sinfoni{$1.11^{+0.52}_{-0.55}$}     & \gravity{$1.06^{+0.58}_{-0.60}$}      &  \sinfoni{$1.05^{+0.58}_{-0.61}$}     & \gravity{$0.97^{+0.62}_{-0.64}$}       & \sinfoni{$1.03^{+0.55}_{-0.54}$}      & \gravity{$1.00^{+0.61}_{-0.63}$}        & \sinfoni{$1.05^{+0.53}_{-0.52}$}       \\
$\phi_{\rm patchy}$         & $\mathcal U(0.0, 1.0)$     & \gravity{$0.49^{+0.30}_{-0.29}$}    & \sinfoni{$0.49^{+0.30}_{-0.30}$}     & \gravity{$\cdots$}                  & \sinfoni{$\cdots$}                   & \gravity{$\cdots$}                    &  \sinfoni{$\cdots$}                   & \gravity{$\cdots$}                     & \sinfoni{$\cdots$}                    & \gravity{$\cdots$}                     & \sinfoni{$\cdots$}                      \\
%$\log S_{\sigma}$           & $\mathcal U(0.0, 3.0)$     & \gravity{$0.056^{+0.006}_{-0.006}$} & \sinfoni{$0.002^{+0.002}_{-0.001}$}  & \gravity{$0.056^{+0.006}_{-0.006}$} & \sinfoni{$0.002^{+0.002}_{-0.001}$}  & \gravity{$\cdots$}                    &  \sinfoni{$\cdots$}                   & \gravity{$0.055^{+0.006}_{-0.006}$} & \sinfoni{$0.002^{+0.002}_{-0.001}$}      & \gravity{$0.051^{+0.007}_{-0.007}$}  & \sinfoni{$0.002^{+0.002}_{-0.001}$} \\
\hline
\end{tabular}
\parbox{1.2\textwidth}{\footnotesize
\textit{Notes:} The reported retrieved values correspond to the
 marginal posterior distribution's median and boundaries of the 68\%
 central credible interval \citep{Andrae2010arxivErrorEstimation}. Retrieved values are color-coded as in Figure \ref{fig:emission_retrieval}, labeling parameters constrained by GRAVITY (green), by SINFONI (red), or jointly fit (blue). $\mathcal U(a, b)$ stands for a uniform prior between $a$ and $b$. $\mathcal N(\mu, \sigma)$ stands for a normal distribution with mean $\mu$ and standard deviation $\sigma$.
}
%\begin{tablenotes}
%\item The reported retrieved values correspond to the
% marginal posterior distribution's median and boundaries of the 68\%
% central credible interval \citep{Andrae2010arxivErrorEstimation}.
%\item Retrieved values are color-coded as in Figure \ref{fig:emission_retrieval}, %labeling parameters constrained by GRAVITY (green), by SINFONI (red), or jointly fit %(blue).
%\item $\mathcal U(a, b)$ stands for a uniform prior between $a$ and $b$. $\mathcal %N(\mu, \sigma)$ stands for a normal distribution with mean $\mu$ and standard deviation $\sigma$.

%\end{tablenotes}
\end{table}
\end{landscape}
}

\phantom{-}
{
\renewcommand{\arraystretch}{1.5}
\renewcommand{\tabcolsep}{0.19cm}
\begin{table}[p]
\centering
\caption{Retrieval posterior of YSES-1b dependence with mass prior values}
\label{table:YSES1b_mass}
%\begin{tabular*}{\linewidth} {@{\extracolsep{\fill}} lccccccc}
\begin{tabular} {rrlrl}
\hline
\hline
%      & \multicolumn{4}{c}{Joint-fit retrievals} \\
Mass prior & \multicolumn{2}{c}{$\mathcal N(14.0, 3.0)$ $M_{\rm Jup}$} & \multicolumn{2}{c}{$\mathcal N(21.8, 3.0)$ $M_{\rm Jup}$} \\
 & \multicolumn{2}{c}{\citet{BohnEtal2020ApJYSES1planetsImaging}} & \multicolumn{2}{c}{\citet{WoodEtal2023ajTHYME9}} \\
Parameter                    &  GRAVITY & SINFONI   &  GRAVITY & SINFONI   \\
\hline
RV (km\,s$^{-1}$)            & \gravity{$21.8^{+1.1}_{-1.1}$}      & \sinfoni{$-0.72^{+0.48}_{-0.48}$}    & \gravity{$21.8^{+1.2}_{-1.2}$}      & \sinfoni{$-0.73^{+0.53}_{-0.49}$}        \\
$\log\ p_1$ (bar)            & \gravity{$-2.78^{+0.34}_{-0.38}$}   & \sinfoni{$-1.398^{+0.078}_{-0.079}$} & \gravity{$-2.86^{+0.39}_{-0.37}$}   & \sinfoni{$-1.382^{+0.087}_{-0.083}$}     \\
$\log\ p_2$ (bar)            & \gravity{$-8.14^{+0.65}_{-0.53}$}   & \sinfoni{$-3.01^{+0.33}_{-0.37}$}    & \gravity{$-7.83^{+0.84}_{-0.69}$}   & \sinfoni{$-3.73^{+0.45}_{-0.46}$}        \\
$\log\ p_3$ (bar)            & \gravity{$0.69^{+0.72}_{-0.47}$}    & \sinfoni{$0.87^{+0.31}_{-0.31}$}     & \gravity{$0.25^{+0.83}_{-0.19}$}    & \sinfoni{$0.97^{+0.39}_{-0.36}$}         \\
$a_1$                        & \gravity{$1.54^{+0.23}_{-0.24}$}    & \sinfoni{$1.60^{+0.20}_{-0.19}$}     & \gravity{$1.55^{+0.27}_{-0.27}$}    & \sinfoni{$1.65^{+0.18}_{-0.19}$}         \\
$a_2$                        & \gravity{$0.351^{+0.015}_{-0.018}$} & \sinfoni{$0.202^{+0.016}_{-0.015}$}  & \gravity{$0.344^{+0.022}_{-0.027}$} & \sinfoni{$0.236^{+0.019}_{-0.018}$}      \\
$T_0$ (K)                    & \gravity{$973.4^{+163.8}_{-186.9}$} & \sinfoni{$1729.6^{+24.3}_{-25.8}$}   & \gravity{$917.8^{+185.1}_{-174.2}$} & \sinfoni{$1733.9^{+22.8}_{-24.2}$}       \\
$M_{\rm p}$ ($M_{\rm Jup}$)  & \joint{$15.6^{+1.5}_{-1.5}$}                                               & \joint{$22.3^{+2.0}_{-2.0}$}                                                    \\
$R_{\rm p}$ ($R_{\rm Jup}$)  & \joint{$1.799^{+0.017}_{-0.016}$}                                          & \joint{$1.793^{+0.017}_{-0.016}$}                                               \\
{[M/H]}                      & \joint{$0.005^{+0.037}_{-0.038}$}                                          & \joint{$0.117^{+0.042}_{-0.042}$}                                               \\
C/O                          & \joint{$0.492^{+0.011}_{-0.011}$}                                          & \joint{$0.485^{+0.011}_{-0.012}$}                                               \\
$\log\delta^{13}$CO          & \joint{$-1.598^{+0.066}_{-0.069}$}                                         & \joint{$-1.573^{+0.067}_{-0.072}$}                                              \\
$\log\ p_{\rm cl}$ (bar)     & \gravity{$0.98^{+0.62}_{-0.70}$}    & \sinfoni{$1.11^{+0.52}_{-0.55}$}     & \gravity{$1.01^{+0.61}_{-0.71}$}    & \sinfoni{$1.08^{+0.54}_{-0.54}$}       \\
$\log S_{\sigma}$            & \gravity{$0.056^{+0.006}_{-0.006}$} & \sinfoni{$0.002^{+0.002}_{-0.001}$}  & \gravity{$0.056^{+0.006}_{-0.006}$} & \sinfoni{$0.002^{+0.002}_{-0.001}$} \\
\hline
\end{tabular}
\parbox{1.\textwidth}{\footnotesize
\textit{Notes:} Values and color coding same as in Table \ref{table:YSES1b_retrieval}.
}
\end{table}
}

% WARNING
%-------------------------------------------------------------------
% Please note that we have included the references to the file aa.dem in
% order to compile it, but we ask you to:
%
% - use BibTeX with the regular commands:
%   \bibliographystyle{aa} % style aa.bst
%   \bibliography{Yourfile} % your references Yourfile.bib
%
% - join the .bib files when you upload your source files
%-------------------------------------------------------------------

\bibliographystyle{aa}
\bibliography{references.bib}

\begin{appendix}
\label{appendix}
\onecolumn
\section{Cross-correlation analysis}
\begin{figure}[t]
\centering
\includegraphics[width=\linewidth, clip]{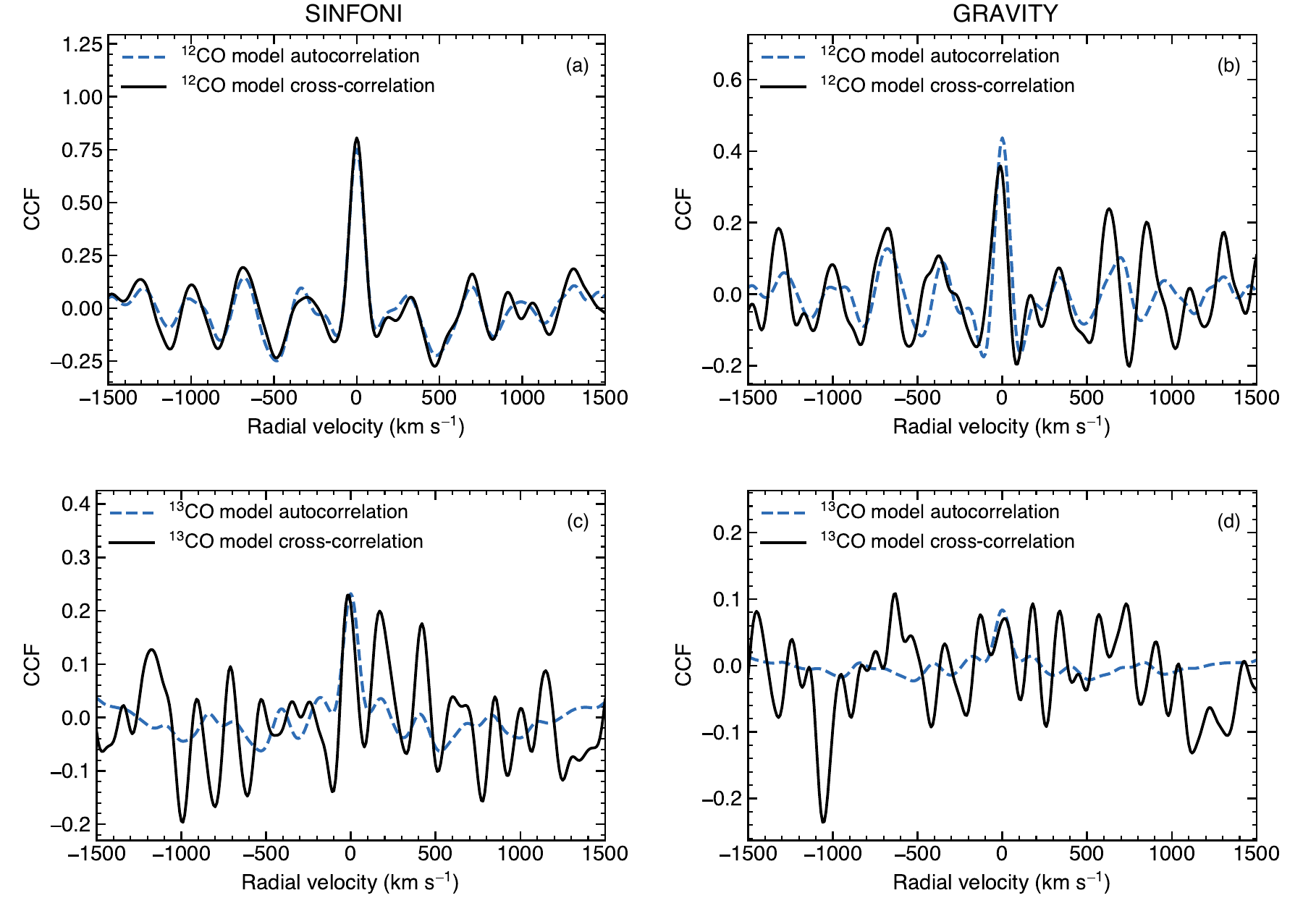}
\caption{Cross-correlation functions (CCFs) between the CO model templates and the residual spectra of YSES~1~b, as a function of radial velocity in the planet rest frame. The panels show SINFONI (left column) and GRAVITY (right column) data correlated with the $^{12}$CO (top row) and $^{13}$CO (bottom row) templates. In each panel, the solid black curve is the cross-correlation of the data with the template. The dashed blue curve is the autocorrelation of the template, shown for reference.}
\label{fig:CCF}
\end{figure}

We performed a cross-correlation analysis of the data residuals (observed spectrum minus the best-fit model without $^{13}$CO) with the $^{13}$CO model template for both instruments. The cross-correlation function (CCF) does not disagree with the results of the retrieval, but it is much less convincing. For spectra with medium resolution (R$\sim$4000) like the ones used in this paper, the CCF is not as sharp as for high-resolution data (e.g., R = 100000). This is the consequence of the individual lines not being resolved in our data, which translates into a shallower CCF response, which in turn is less constraining and purely qualitative. 
Figure~\ref{fig:CCF} shows the results of the cross-correlation analysis done on $^{13}$CO as well as on $^{12}$CO (used as a test). The $^{12}$CO signal peaks at 0 km/s as predicted by the autocorrelation in both instruments, indicating that model and data share the same velocity frame, while the $^{13}$CO signal is only marginally visible: for SINFONI there is a peak at 0 km/s at about the predicted height but with noise peaks of comparable amplitude, and for GRAVITY the noise is too large to identify the peak. For $^{13}$CO, the template scaling factor is 0.62$\pm$0.24 for SINFONI and 0.85$\pm$0.87 for GRAVITY, versus 1 expected for perfect match. While for $^{12}$CO the template scaling is 1.07$\pm$0.05 for SINFONI and 0.77$\pm$0.17 for GRAVITY. 

\end{appendix}

\end{document}